\documentclass[11pt]{article}
\usepackage[T1]{fontenc}
\usepackage[utf8]{inputenc}
\usepackage{lmodern}
\usepackage{textcomp}
\usepackage{amsmath,amssymb}
\usepackage[margin=1in]{geometry}
\usepackage{graphicx}
\usepackage{longtable,booktabs,array,calc}
\usepackage{pdflscape}
\usepackage{microtype}
\usepackage{newunicodechar}
\usepackage[hidelinks]{hyperref}
\usepackage{url}
\providecommand{\tightlist}{\setlength{\itemsep}{0pt}\setlength{\parskip}{0pt}}
\newunicodechar{±}{\ensuremath{\pm}}
\newunicodechar{²}{\textsuperscript{2}}
\newunicodechar{µ}{\textmu{}}
\newunicodechar{·}{\ensuremath{\cdot}}
\newunicodechar{¹}{\textsuperscript{1}}
\newunicodechar{³}{\textsuperscript{3}}
\newunicodechar{×}{\ensuremath{\times}}
\newunicodechar{Σ}{\ensuremath{\Sigma}}
\newunicodechar{λ}{\ensuremath{\lambda}}
\newunicodechar{μ}{\ensuremath{\mu}}
\newunicodechar{ᵏ}{\textsuperscript{\textit{k}}}
\newunicodechar{ᵢ}{\textsubscript{\textit{i}}}
\newunicodechar{⁰}{\textsuperscript{0}}
\newunicodechar{⁴}{\textsuperscript{4}}
\newunicodechar{⁵}{\textsuperscript{5}}
\newunicodechar{⁶}{\textsuperscript{6}}
\newunicodechar{⁷}{\textsuperscript{7}}
\newunicodechar{⁸}{\textsuperscript{8}}
\newunicodechar{⁹}{\textsuperscript{9}}
\newunicodechar{⁻}{\textsuperscript{\ensuremath{-}}}
\newunicodechar{ⁿ}{\textsuperscript{\textit{n}}}
\newunicodechar{₀}{\textsubscript{0}}
\newunicodechar{₁}{\textsubscript{1}}
\newunicodechar{₂}{\textsubscript{2}}
\newunicodechar{ₖ}{\ensuremath{_{k}}}
\newunicodechar{ₙ}{\textsubscript{\textit{n}}}
\newunicodechar{ⱼ}{\textsubscript{\textit{j}}}
\newunicodechar{→}{\ensuremath{\rightarrow}}
\newunicodechar{⇐}{\ensuremath{\Leftarrow}}
\newunicodechar{⇒}{\ensuremath{\Rightarrow}}
\newunicodechar{∈}{\ensuremath{\in}}
\newunicodechar{∎}{\ensuremath{\blacksquare}}
\newunicodechar{∏}{\ensuremath{\prod}}
\newunicodechar{−}{\ensuremath{-}}
\newunicodechar{∘}{\ensuremath{\circ}}
\newunicodechar{∩}{\ensuremath{\cap}}
\newunicodechar{≈}{\ensuremath{\approx}}
\newunicodechar{≤}{\ensuremath{\leq}}
\newunicodechar{≥}{\ensuremath{\geq}}
\newunicodechar{≻}{\ensuremath{\succ}}
\newunicodechar{≽}{\ensuremath{\succcurlyeq}}
\newunicodechar{⟨}{\ensuremath{\langle}}
\newunicodechar{⟩}{\ensuremath{\rangle}}
\newunicodechar{₋}{\ensuremath{_{-}}}
\newunicodechar{ʳ}{\ensuremath{^{r}}}

\title{The Number of Threshold Functions of Ten Variables: Exact Enumeration by Cofactor Recursion and Certificate-Guided Pruning}
\author{Tejaswi Gowda\\ \small Arizona State University}
\date{1 December 2026; revised 8 December 2026 (v3)}

\begin{document}
\maketitle

\begin{abstract}
We compute the number of Boolean threshold functions of ten variables, A000609(10) = 4,728,660,917,276,019,846,718, the first new term of this sequence since 2006, together with 1,435,237,331,612 canonical threshold functions. The count rests on an exact cofactor recursion: a positive function F = x·A + B is threshold exactly when the weight cones of its cofactors intersect with a smaller threshold for A, a statement whose one direction dates to the min-max literal factor tree (MMLFT) synthesis method and whose weakest-variable form was published in 2023. Applied level by level, the recursion tests pairs of (n − 1)-variable functions; every acceptance carries verified integer weights and every rejection a Farkas certificate. The key to n = 10 is certificate-guided pruning: each certificate learned for a cofactor A becomes a condition on B that cuts whole branches of an index trie, reducing about 1.9 × 10¹⁴ candidate pairs to 1.1 × 10¹³ and the computation from an estimated 4,750 A100-hours to 137 CPU node-hours. An independent recount that splits on the strongest variable and shares no code with the enumeration reproduces the count exactly, and the self-dual subtotal equals A000609(9). Along the way we release all 993,061,484 canonical threshold functions of nine variables with verified weights, reproduce every earlier term, independently confirm recent extensions of OEIS A109455 and library counts from the threshold-logic literature, and measure the original MMLFT rules and four LP-free extensions against this ground truth.
\end{abstract}

\section{Introduction}

Deciding whether a Boolean function is a threshold function, and counting how many there are, are two faces of one geometric question: which subsets of the hypercube's vertices can a hyperplane cut off? This paper answers both with a single exact test built from a decomposition that was originally designed for circuit synthesis.

\subsection{Why threshold functions matter again}

A threshold function outputs 1 exactly when a weighted sum of its inputs reaches a threshold. Threshold logic was studied intensively in the 1960s as an alternative to AND/OR logic \cite{r1,r7,r8,r10,r29}. It has returned because several device families compute a weighted sum natively: resonant tunnelling diodes, memristive crossbars, spintronic and single-electron devices, and quantum-dot cellular automata \cite{r23}. Binarized neural networks reduce each neuron to a threshold gate \cite{r33}. In every case, a synthesis tool must repeatedly ask whether a sub-function fits in one gate and, if so, with which weights. This is the \emph{identification} problem \cite{r14,r15,r17}.

\subsection{The identification problem}

Identification can always be solved exactly with linear programming (LP) over the truth table. Synthesis flows call it millions of times, however, so a line of work has sought fast methods that avoid LP or ILP solvers \cite{r14,r15,r18,r19,r20,r21,r22}.

An earlier method by Gowda, Vrudhula and Konjevod \cite{r34} detected threshold gates from patterns in a factored form, using closure rules for AND, OR and fresh literals. Gowda and Vrudhula's 2008 method \cite{r14} factors a positive function as F = x·A + B around a \emph{min-max literal} x. It assigns weights bottom up and combines the two cofactors when their weight vectors coincide. The 2011 journal version \cite{r15} added weight equalization across cofactors. Both are sound but incomplete: when the cofactors' locally chosen weights disagree, the function is declared non-threshold, even when it is threshold.

\subsection{The enumeration problem}

The number of threshold functions of n variables is a classical hard sequence, OEIS A000609 \cite{r6}. Exact values took decades:

\begin{itemize}
\tightlist
\item
  n ≤ 6: Muroga, Toda and Kondo, 1962 \cite{r2}.
\item
  n = 7: Winder, 1965 \cite{r3}.
\item
  n = 8: Muroga, Tsuboi and Baugh, 1970 \cite{r4}.
\item
  n = 9: Gruzling, 2006 \cite{r5}.
\end{itemize}

No value for n = 10 has been published. The logarithm of the count is known to grow as n² \cite{r12}, with finer asymptotics proposed by Irmatov \cite{r13} and, in 2026, a proof that the count is 2·C(2ⁿ − 1, n)(1 + O(n⁻⁹⁹)) \cite{r37}. The exact values show how slowly that regime is reached: 2·C(2ⁿ − 1, n) exceeds A000609(n) by a factor of 45 at n = 8, 85 at n = 9 and, by the estimate of Section 9.2, about 140 at n = 10. Every exact computation so far has rested on large numbers of LP feasibility tests over carefully reduced candidate sets.

\subsection{This paper}

This paper reports A000609(10) = 4,728,660,917,276,019,846,718, the number of threshold functions of ten variables and the first new term of the sequence since 2006, together with the 1,435,237,331,612 canonical functions it counts. The count rests on one observation: Lemma 1 of \cite{r14} is one direction of an equivalence. The equivalence itself, for a split on the weakest variable, was published by Li et al.~in 2023 \cite{r21}. Restated with weight cones, it is an exact characterization that holds for any split variable, and it turns the synthesis decomposition into both an exact recognizer and a level-by-level enumerator. Our contributions:

\begin{enumerate}
\def\labelenumi{\arabic{enumi}.}
\tightlist
\item
  \textbf{A000609(10).} The first new term since 2006, 4,728,660,917,276,019,846,718, with 1,435,237,331,612 canonical threshold functions, computed by certificate-guided pruning in 137 CPU node-hours checked by the self-dual identity against A000609(9), and confirmed by an independent recount by a second recursion (Section 9).
\item
  \textbf{Characterization.} The original MMLFT rules accept almost exactly the chain-shaped factor trees. Their coverage falls from 90\% (n = 5) to 10.9\% (n = 7) of canonical threshold functions (Section 4).
\item
  \textbf{LP-free extensions.} Four extensions, all LP-free, reach 99.7\% at n = 6 and 94.8\% at n = 7 with zero false accepts (Section 5).
\item
  \textbf{Exact recognition.} A small exact step at the failing node gives 100\%, with verified weights for every ``yes'' and a checkable certificate for every ``no'' (Section 6).
\item
  \textbf{Enumeration.} Pair recursion with stored realizations and a certificate cache reproduces A000609 through n = 9 and extends it to n = 10. It sends 8.3\% of candidate pairs to an LP at n = 8 and 5.3\% at n = 9 (Section 7).
\item
  \textbf{By-products.} An independent check of A109455 through n = 8, confirming the 2026 correction and extension of that sequence (Section 8).
\end{enumerate}

\section{Background}

Everything in this paper rests on five classical facts: threshold functions reduce to positive ones, their realizing weights form a convex cone, the variables are totally preordered, Chow parameters determine the function, and non-threshold functions have short combinatorial certificates.

\subsection{Threshold functions and realizations}

A Boolean function F on n variables is a \emph{threshold function} if there are real weights w = (w₁, \ldots, wₙ) and a threshold T such that F(p) = 1 exactly when w·p ≥ T, for every point p ∈ \{0,1\}ⁿ. The pair {[}w; T{]} is a \emph{realization}. Weights can always be taken as integers \cite{r1}. Complementing a variable negates its weight, so every threshold function is a positive (monotone) threshold function with some inputs complemented. We work with positive functions throughout and recover general counts by allowing each relevant variable to be complemented.

\subsection{The realization cone}

For a positive function G, let cone(G) be the set of non-negative weight vectors w that realize G with some threshold. A vector w is in cone(G) exactly when every minimal true point outweighs every maximal false point:

\begin{equation*}
\min_{p \in \mathrm{MinT}(G)} w \cdot p \;>\; \max_{q \in \mathrm{MaxF}(G)} w \cdot q
\end{equation*}

These are linear inequalities, so cone(G) is a convex polyhedral cone. Because the cone is invariant under scaling, the strict inequality can be written as w·p ≥ T for every p in MinT(G) and w·q ≤ T − 1 for every q in MaxF(G), with w ≥ 0. Deciding whether cone(G) is non-empty is then an LP feasibility problem in the n + 1 variables (w, T) with \textbar MinT(G)\textbar{} + \textbar MaxF(G)\textbar{} constraints.

\subsection{Variable order and regularity}

Write xᵢ ≽ xⱼ if F with xᵢ = 1, xⱼ = 0 is at least F with xᵢ = 0, xⱼ = 1. For a threshold function, ≽ is a total preorder, and some realization orders its weights the same way \cite{r1}. Functions whose ≽ is total are called \emph{2-monotone} or \emph{regular}. Every threshold function is regular. We write xᵢ ≻ xⱼ when xᵢ ≽ xⱼ but not xⱼ ≽ xᵢ. The converse holds for n ≤ 5 and first fails at n = 6, which our data confirm: there are 1,173 regular positive functions of 6 variables in a fixed order and 1,113 threshold ones.

Two consequences are used heavily. First, fixing the order x₁ ≽ \ldots{} ≽ xₙ gives exactly one representative per permutation class, the \emph{canonical} function. When variables tie, swapping them leaves F unchanged, so the canonical truth table is unique even though ≽ is only a preorder. Second, under an ordered realization, only shift-minimal true points and shift-maximal false points constrain the cone. A point is shift-minimal if moving any of its ones to a weaker variable, or deleting one, makes it false. This reduction is due to Peled and Simeone \cite{r11}.

\subsection{Chow parameters}

The Chow parameters of F are its number of true points together with, for each variable, the number of true points with that variable set to 1 \cite{r7}. Chow proved that they determine a threshold function uniquely among all Boolean functions. They also order the variables consistently with ≽. They have long been used to guess weights \cite{r9,r10,r30}, but they are not weights themselves in general.

\subsection{Certificates of non-threshold-ness}

By LP duality (Farkas' lemma), F is not threshold exactly when there are non-negative integers λ on minimal true points and μ on maximal false points with equal, positive totals, such that Σλ·p ≤ Σμ·q in every coordinate. For any non-negative w and threshold T this would give mass·T ≤ w·Σλp ≤ w·Σμq \textless{} mass·T, a contradiction. This is a form of Elgot's and Chow's \emph{asummability} \cite{r7,r8}. When two variables are incomparable under ≽, a certificate with two true and two false points exists. By Carathéodory's theorem, a certificate never needs more than n + 2 points \cite{r31}.

\subsection{Prior work on enumeration}

{\small
\begin{longtable}[]{@{}lll@{}}
\toprule\noalign{}
n & threshold functions (A000609) & first computed by \\
\midrule\noalign{}
\endhead
\bottomrule\noalign{}
\endlastfoot
6 & 15,\allowbreak{}028,134 & Muroga, Toda and Kondo, 1962 \cite{r2} \\
7 & 8,\allowbreak{}378,070,\allowbreak{}864 & Winder, 1965 \cite{r3} \\
8 & 17,\allowbreak{}561,539,\allowbreak{}552,946 & Muroga, Tsuboi and Baugh, 1970 \cite{r4} \\
9 & 144,\allowbreak{}130,531,\allowbreak{}453,121,\allowbreak{}108 & Gruzling, 2006 \cite{r5} \\
\end{longtable}}

Muroga et al.~counted canonical positive self-dual threshold functions of 9 variables and tested each candidate by the simplex method \cite{r4}. The self-dual correspondence, that A000609(n) equals the number of self-dual threshold functions of n + 1 variables, is noted in OEIS \cite{r6,r28}. Related counts include classes under permutation and input negation (A000617 for n or fewer variables, A000619 for exactly n), labelled positive threshold functions (A002078), classes under input negation (A002079), and classes under permutation (A109455) \cite{r6,r25}. Chamber counts of a moduli-space wall decomposition were recently shown to be in bijection with a subclass of threshold functions and computed for n ≤ 9 \cite{r27}. For two-dimensional k-valued threshold functions an exact formula is known \cite{r26}. The 9-variable class count A000617(9) = 993,061,484 was first obtained by Tautenhahn \cite{r38}; our level 9 reproduces it independently.

\subsection{Prior work on identification}

LP- and ILP-based identification inside synthesis goes back at least to Zhang et al.~\cite{r17}. Gowda, Vrudhula and Konjevod first proposed pattern-based, non-ILP detection in a factored form \cite{r34}. Gowda and Vrudhula then introduced the cofactor-tree approach \cite{r14,r15,r16}. Later non-ILP methods have pushed coverage up:

\begin{itemize}
\tightlist
\item
  Neutzling et al.~report the first heuristic that identifies every threshold function of up to six variables \cite{r18}.
\item
  A redundancy-removal method with comprehensive weight assignment identifies every 8-input threshold function without ILP \cite{r19}.
\item
  A new necessary condition speeds this up with negligible overhead \cite{r20}.
\item
  A necessary and sufficient constructive condition was proposed in 2023 \cite{r21}, and 9-input identification has since been targeted \cite{r22}.
\end{itemize}

Exact identification is therefore not new by itself. What is new here is the exact cone form of the cofactor merge, what the original rules provably capture, and the use of that merge as the engine of an enumerator. Closest to this paper, Li et al.~\cite{r21} prove the equivalence of Theorem 1 for a split on the weakest variable: an (n + 1)-variable function is threshold exactly when its two cofactors share a weight vector whose thresholds differ by a positive amount no larger than the smallest remaining weight. Its ⇐ direction is Lemma 1 of \cite{r14}, which \cite{r21} does not cite. They search for the shared vector with a heuristic weight assignment over the combined inequality systems of the two cofactors, identify every 8-input class, and name a 9-input library as future work, noting that none was available. This paper differs in four ways: the condition is stated as a cone intersection and holds for any split variable; it is decided exactly, with a certificate for every ``no''; the 2008 rules are characterized against it; and it drives an exhaustive enumeration whose stored level 9 is such a library. Our levels also reproduce the per-size totals of {[}21, Table 5{]}: the canonical threshold functions that depend on exactly n variables number 17, 92, 994, 28,262 and 2,700,791 for n = 4 to 8.

\section{The cofactor decomposition and the weight-cone theorem}

The merge rule of the cofactor tree is exact once it asks whether two cones intersect, rather than whether two particular vectors are equal.

\subsection{The decomposition}

Let F be positive, given as its complete sum (prime implicants, which for a positive function are its minimal true points). For any variable x, write

\begin{equation*}
F = x \cdot A + B, \qquad A = F|_{x=1}, \quad B = F|_{x=0}, \quad B \le A.
\end{equation*}

In the MMLFT \cite{r14}, x is the \emph{min-max literal}: the variable occurring most often among the shortest prime implicants, with ties broken by the next length. For a threshold function this variable has a largest weight. Recursing on A and B ends at leaves (AND, OR, a literal, 0 or 1), which are all threshold.

\subsection{The theorem}

\textbf{Theorem 1 (weight-cone merge; cf.~{[}14, Lemma 1{]} and {[}21, Theorem 1{]}).} Let F = x·A + B with B ≤ A, for any variable x. Then F is a threshold function if and only if A and B are threshold functions and there is a weight vector w in cone(A) ∩ cone(B) whose admissible threshold ranges allow \(T_{A}\) \textless{} \(T_{B}\), or \(T_{A}\) = \(T_{B}\) when A = B. When such w, \(T_{A}\), \(T_{B}\) exist, a realization is

\begin{equation*}
F = [\, w,\; w_x = T_B - T_A \;;\; T_B \,].
\end{equation*}

\emph{Proof.} (⇐) This is Lemma 1 of \cite{r14} and holds for any x. For a point with x = 0, the sum is w·p, which reaches \(T_{B}\) exactly when B(p) = 1. For x = 1, the sum is w·p + \(T_{B}\) − \(T_{A}\), which reaches \(T_{B}\) exactly when w·p ≥ \(T_{A}\), that is, when A(p) = 1. (⇒) If F = {[}w, \(w_{x}\); T{]}, then setting x = 0 gives B = {[}w; T{]} and setting x = 1 gives A = {[}w; T − \(w_{x}\){]}. Both cofactors are realized by the same w, with \(T_{A}\) = T − \(w_{x}\) ≤ \(T_{B}\) = T. ∎

\begin{figure}[tbp]
\centering
\includegraphics[width=\linewidth]{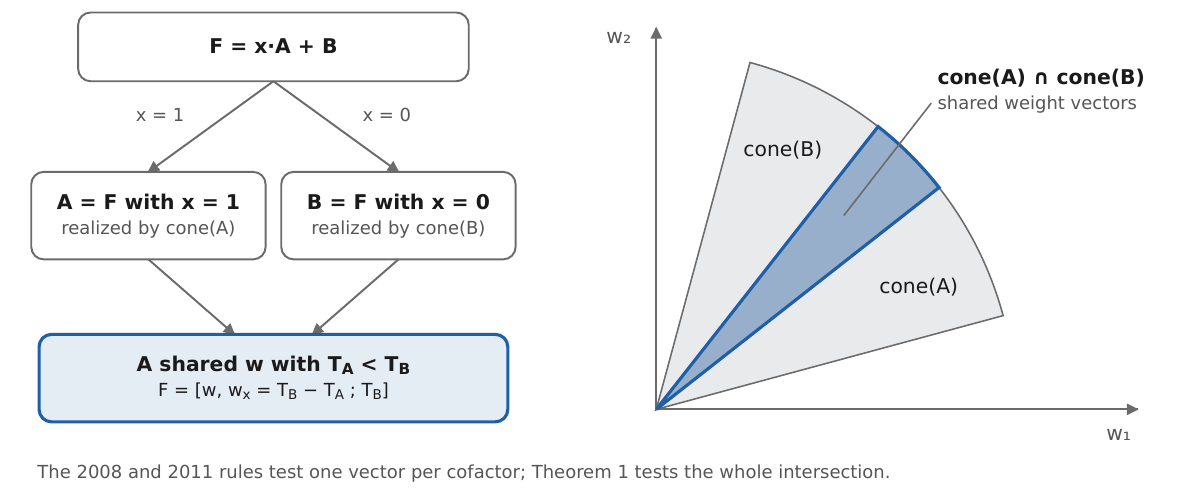}
\caption{The cofactor split and the weight-cone merge of Theorem 1 (schematic, two weight dimensions)}
\label{fig:1}
\end{figure}

Any vector in the shaded intersection of Figure 1, with a smaller threshold for A, realizes F by Lemma 1; an empty intersection means F is not threshold.

Two features matter. First, the split variable is arbitrary: the min-max literal is a convenience for synthesis, not a requirement for correctness. Second, when A and B are both threshold, deciding cone(A) ∩ cone(B) is a single LP feasibility problem, so the condition is no harder than recognizing F directly. Both cones live in the common space of weights on the variables other than x, and a variable on which B does not depend still enters cone(B) through B's maximal false points, which is the ``sum of don't-cares'' condition of Section 4. With explicit thresholds the merge is one linear system: w ≥ 0, w·p ≥ \(T_{A}\) on MinT(A), w·q ≤ \(T_{A}\) − 1 on MaxF(A), the same for B with \(T_{B}\), and \(T_{A}\) ≤ \(T_{B}\). When B \textless{} A, every solution has \(T_{A}\) \textless{} \(T_{B}\), because a point with A = 1 and B = 0 lies between the two thresholds; when A = B, x is irrelevant and \(w_{x}\) = 0.

\subsection{Where the original rules stop}

The 2008 rules assign one vector to each node bottom up. A leaf copies its sister's weights. Don't-care variables receive strictly smaller weights (Lemma 2 of \cite{r14}). Children with non-nested supports reject F (Lemma 5). Children with different vectors also reject F, a case that \cite{r14} acknowledges may or may not be threshold.

The 2011 \texttt{tryEqualizeWeights} step \cite{r15,r16} tries one cofactor's weights on the other and a combined vector. It still rejects when the cofactors' ≽ orders disagree, which the dissertation calls pessimistic \cite{r16}. In the language of Theorem 1, both versions test one or two points of cone(A) and cone(B) instead of their intersection.

\section{What the original rules capture}

The 2008 rules accept 85\% of canonical threshold functions whose factor tree is a chain, and about 14\% of the rest.

\textbf{Setup.} Ground truth is the full set of positive threshold functions, generated from integer weight vectors and permuted. Its counts match the known values 3, 6, 20, 150, 3,287 and 244,158 for n = 1 to 6. For n = 7 we use the 29,375 canonical functions, a set that stopped growing at weight bounds 18, 22 and 26. The recognizer is a reconstruction of the published rules: leaf copying, Lemma 2 resynthesis, Lemma 5 and identical-weight merging, applied to the complete sum without restructuring. Leaves copy their sister's weights exactly, and weight vectors are compared up to a positive scale.

\textbf{Coverage falls with n.} The rules recognize 89.9\% of canonical threshold functions at n = 5, 49.7\% at n = 6 and 10.9\% at n = 7.

\textbf{The accepted class.} Call a factor-tree node a \emph{merge node} if both its children are non-leaves. Acceptance depends almost entirely on how many merge nodes the tree has:

{\small
\begin{longtable}[]{@{}ll@{}}
\toprule\noalign{}
merge nodes (canonical, n = 6) & accepted \\
\midrule\noalign{}
\endhead
\bottomrule\noalign{}
\endlastfoot
0 (chain-shaped tree) & 477 of 563 (85\%) \\
1 & 66 of 484 (14\%) \\
2 & 10 of 66 (15\%) \\
\end{longtable}}

At a node with a leaf child, the leaf adopts its sister's vector, so no disagreement can arise. At a merge node, each child's vector is chosen with no knowledge of the other, and they rarely coincide even though a common vector usually exists.

The smallest failures appear at n = 5. One is F = ab + acd + ace + ade + bcd + bce + bde + cde, realized by {[}3, 3, 2, 2, 2; 6{]}. Splitting on a, its cofactors A = b + cd + ce + de and B = bcd + bce + bde + cde receive (2, 1, 1, 1) and (1, 1, 1, 1) on (b, c, d, e), and F is rejected. Yet (3, 2, 2, 2) realizes both, with thresholds 3 and 6 (Figure 2). Chain-shaped functions are a shrinking fraction of all threshold functions as n grows, which explains the collapse in coverage. The chain-shaped class strictly contains the unate cascades (nested canalizing functions) recognized by the 2007 heuristic: majority, ab + ac + bc, is chain-shaped but not a cascade (Section 4.1).

\begin{figure}[tbp]
\centering
\includegraphics[width=\linewidth]{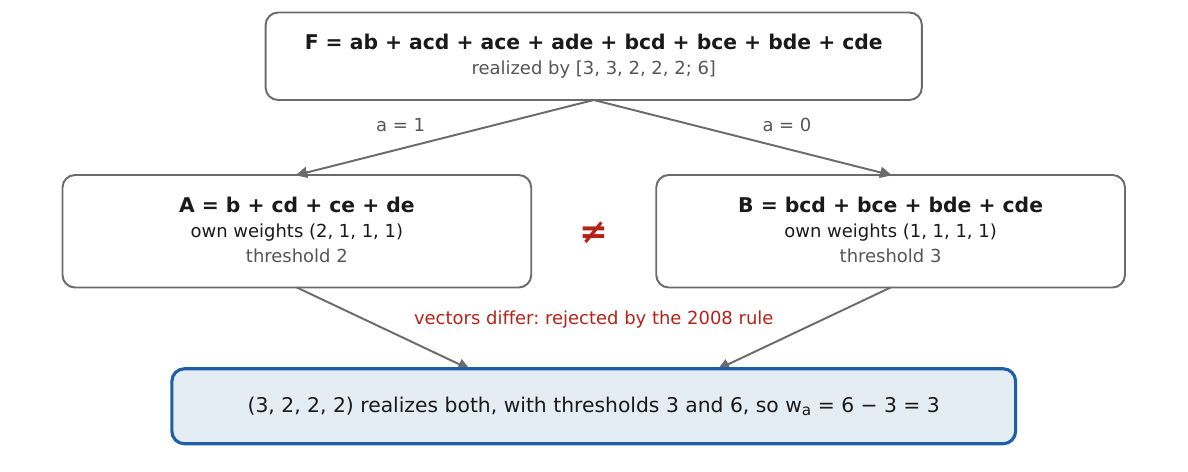}
\caption{A merge-node failure of the 2008 rules at n = 5, reproduced with the reconstructed rules}
\label{fig:2}
\end{figure}

\textbf{A second gap.} The 15\% of chain-shaped functions that are missed fail for a different reason. Lemma 2 asks each don't-care to weigh less than each relevant variable, but feasibility requires their \emph{sum} to stay below the threshold. For example, ab + ac + bcde needs b, c \textgreater{} d + e.

\subsection{The lineage, measured}

Each generation of the method recognizes a strictly larger class, and the jumps are large. The 2007 n-input heuristic \cite{r34} recognizes a function as one gate using three rules: AND and OR are threshold; a threshold f stays threshold when OR-ed with fresh literals; and it stays threshold when AND-ed with fresh literals. Its class is exactly the positive \emph{unate cascades} x₁ ∘ (x₂ ∘ (\ldots)), where each ∘ is AND or OR over blocks of variables. Up to permutation there are 2ⁿ + 1 of them (Section 7 counts canonical functions the same way): for k relevant variables a cascade is fixed by the k − 1 choices of AND or OR between consecutive variables of x₁ ∘₁ (x₂ ∘₂ (\ldots{} ∘ₖ₋₁ xₖ)), where repeated operators merge variables into symmetric blocks, so there are 2ᵏ⁻¹ of them; the two constants complete the count. Our data match this for n = 3 to 7.

\begin{landscape}
{\footnotesize
\begin{longtable}[]{@{}
  >{\raggedright\arraybackslash}p{(\columnwidth - 14\tabcolsep) * \real{0.1458}}
  >{\raggedright\arraybackslash}p{(\columnwidth - 14\tabcolsep) * \real{0.0625}}
  >{\raggedright\arraybackslash}p{(\columnwidth - 14\tabcolsep) * \real{0.0729}}
  >{\raggedright\arraybackslash}p{(\columnwidth - 14\tabcolsep) * \real{0.0833}}
  >{\raggedright\arraybackslash}p{(\columnwidth - 14\tabcolsep) * \real{0.1146}}
  >{\raggedright\arraybackslash}p{(\columnwidth - 14\tabcolsep) * \real{0.1354}}
  >{\raggedright\arraybackslash}p{(\columnwidth - 14\tabcolsep) * \real{0.0625}}
  >{\raggedright\arraybackslash}p{(\columnwidth - 14\tabcolsep) * \real{0.3229}}@{}}
\toprule\noalign{}
\begin{minipage}[b]{\linewidth}\raggedright
\end{minipage} & \begin{minipage}[b]{\linewidth}\raggedright
n = 5
\end{minipage} & \begin{minipage}[b]{\linewidth}\raggedright
n = 6
\end{minipage} & \begin{minipage}[b]{\linewidth}\raggedright
n = 7
\end{minipage} & \begin{minipage}[b]{\linewidth}\raggedright
n = 8
\end{minipage} & \begin{minipage}[b]{\linewidth}\raggedright
n = 9
\end{minipage} & \begin{minipage}[b]{\linewidth}\raggedright
n = 10
\end{minipage} & \begin{minipage}[b]{\linewidth}\raggedright
status
\end{minipage} \\
\midrule\noalign{}
\endhead
\bottomrule\noalign{}
\endlastfoot
canonical threshold functions (count) & 119 & 1,\allowbreak{}113 & 29,\allowbreak{}375 & 2,\allowbreak{}730,166 & 993,\allowbreak{}061,484 & 1,\allowbreak{}435,237,\allowbreak{}331,612 & n ≤ 9 enumerated here; n = 9 in 30 min on one A100 with 48 CPU cores; n = 10 counted on CPU nodes in 137 node-hours (Section 9) \\
all threshold functions, A000609 (count) & 94,\allowbreak{}572 & 15,\allowbreak{}028,134 & 8,\allowbreak{}378,070,\allowbreak{}864 & 17,\allowbreak{}561,539,\allowbreak{}552,946 & 144,\allowbreak{}130,531,\allowbreak{}453,121,\allowbreak{}108 & 4,\allowbreak{}728,660,\allowbreak{}917,276,\allowbreak{}019,846,\allowbreak{}718 & n ≤ 9 reproduced here, n = 9 independently of \cite{r5}, with the self-dual subtotal equal to A000609(8); n = 10 new here, with the self-dual subtotal equal to A000609(9) \\
candidate pairs for this level (count) & 119 & 1,\allowbreak{}173 & 39,\allowbreak{}033 & 7,\allowbreak{}087,744 & 11,\allowbreak{}017,931,\allowbreak{}200 & ≈ 1.9 × 10¹⁴ (sampled) & n = 9 measured exactly on one A100 in 14.4 s (7.45 × 10¹² pair tests), after the kernel reproduced 7,\allowbreak{}087,744 at n = 8 \\
2007 heuristic (unate cascades) \cite{r34} & 27.7\% & 5.8\% & 0.4\% & 0.0094\% & 0.000052\% & --- & count is exactly 2ⁿ + 1: 257 at n = 8, as predicted; n = 9 share exact (513 of 993,\allowbreak{}061,484) \\
chain-shaped factor trees (reference) & 89.1\% & 50.6\% & 12.4\% & 0.97\% & 0.0215\% & --- & n = 8 and n = 9 exhaustive (26,\allowbreak{}617 and 213,\allowbreak{}590 functions) \\
2008 MMLFT rules \cite{r14} & 89.9\% & 49.7\% & 10.9\% & 0.71\% & 0.0117\% & --- & n = 8 and n = 9 exhaustive (19,\allowbreak{}249 and 116,\allowbreak{}113 functions) \\
all four LP-free extensions (Section 5) & 100\% & 99.7\% & 94.8\% & 66.9\% & 24.7\% & --- & n = 8 exhaustive (1,\allowbreak{}826,828 functions; an earlier script gave 1,\allowbreak{}826,917 because one midpoint was computed in floating point); n = 9 exhaustive (244,\allowbreak{}885,598 of 993,\allowbreak{}061,484; 11 functions whose midpoint arithmetic exceeded 128 bits were decided with unbounded integers, 5 recognized) \\
exact recognizer (Section 6) & 100\% & 100\% & 100\% & 100\% & 100\% & 100\% by construction & exhaustively validated for n ≤ 7; at n = 8 and n = 9 the same exact test decided every candidate pair and reproduced A000609(8) and A000609(9) \\
\end{longtable}}
\end{landscape}

Percentages are shares of canonical threshold functions. Every measured cell is exhaustive; --- marks n = 10 cells that would need the functions themselves; the n = 10 run counts them without storing them.

The n = 8 column shows how fast every heuristic falls away: the original rules recognize under 1\% of canonical threshold functions, and even all four extensions recognize only two thirds. At n = 9 the extensions recognize a quarter, and the original rules about one function in ten thousand.

Every unate cascade is chain-shaped, at every n tested. The 2008 rules accept slightly more than the chain-shaped count at n = 5, because some merge nodes happen to agree, and slightly less at n = 6 and 7, because of the don't-care gap above. The 2011 equalization step \cite{r15} was not reimplemented, so it is not shown.

\section{LP-free extensions}

Four extensions, none of which calls an LP solver, lift coverage to 99.7\% at n = 6 and 94.8\% at n = 7. Each keeps the tree and Theorem 1, and only searches cone(A) ∩ cone(B) more widely. Every candidate realization is checked against the truth table, so false accepts are impossible by construction.

\begin{itemize}
\tightlist
\item
  \textbf{E1, scaled resynthesis.} Try weights k·w on the smaller child's support and weight 1 on its don't-cares, for k = 2, 3, \ldots, \textbar U\textbar{} + 1. This closes the ``sum of don't-cares'' gap of Section 4.
\item
  \textbf{E2, alternative vectors and ties.} On a mismatch, try \(W_{A}\) on both children, then \(W_{B}\). Build a tree for every tied min-max literal instead of breaking ties arbitrarily.
\item
  \textbf{E3, midpoint vectors.} Extend the smaller child's vector to the larger child's support by giving each of its don't-cares the larger vector's weight, rescale both to a common sum over the smaller child's support, and try λ\(W_{A}\) + (1 − λ)\(W_{B}\) for λ ∈ \{1/3, 1/2, 2/3\}, scaled to integers. Candidates are tried in a fixed order (either child's vector, then the midpoints), and the first four that realize the node are kept as its beam. Because cones are convex, a common vector often lies near this segment.
\item
  \textbf{E4, Chow proposals.} At each node G, propose two common vectors: G's own Chow parameters, and their dense ranks (1 for the smallest value, 2 for the next, with ties sharing a rank). This brings information about the node's function as a whole, not just its cofactors' vectors, into a bottom-up procedure.
\end{itemize}

\begin{figure}[tbp]
\centering
\includegraphics[width=\linewidth]{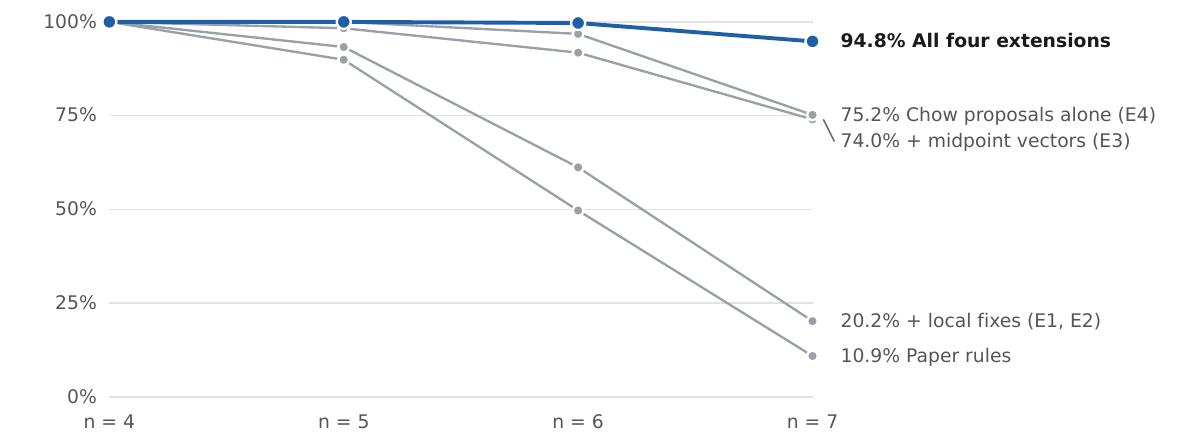}
\caption{Coverage of the original rules and the LP-free extensions on canonical positive threshold functions (27, 119, 1,113 and 29,375 at n = 4–7; this work)}
\label{fig:3}
\end{figure}

E4 is the strongest single addition, and the combination is far stronger than any part. At n = 7, Chow proposals alone reach 75.2\% and E1--E3 together 74.0\%. Together they reach 94.8\%, far more than either, because they fail on different functions.

Cost is about 1 ms per function for the original rules and 14 ms with all four extensions at n = 7, in unoptimized Python.

\section{Exact recognition with two-sided certificates}

Deciding Theorem 1's condition exactly at whichever node the heuristics fail gives a recognizer that is correct on every function tested, with a proof attached to every answer.

\textbf{Exact step.} At a failing node G = x·A + B, solve the feasibility system of Section 2.2 for G. It is enough to use G's shift-minimal true points and shift-maximal false points, together with the order constraints wᵢ ≥ wⱼ for xᵢ ≻ xⱼ and wᵢ = wⱼ for symmetric variables \cite{r11}. At n = 7 this averages about 27 rows. The rational vertex solution returned by HiGHS \cite{r24} is scaled to integers and verified on every input point, so floating-point error can never produce a wrong answer, and no ILP is needed. If G is not threshold, neither is F, because Theorem 1 requires both cofactors to be threshold. The exact step uses G's own system, without the don't-care orderings that ancestors impose on the heuristics. If its realization does not fit a merge higher up, the exact step runs again at that ancestor, up to the root if necessary; a ``no'' at any node is final, because every node is a subfunction of F. Regularity of G is checked first: incomparable variables give the two-true, two-false certificate below without an LP.

\textbf{Certificates.} A ``yes'' carries integer weights and a threshold. A ``no'' carries integer multiplicities λ and μ as in Section 2.5, verified exactly in integer arithmetic. For non-regular functions, the two-true, two-false certificate is produced directly without any LP. A typical case is ab + cd, certified by ab + cd versus ad + bc.

\textbf{Validation.} Every answer below was independently re-checked, and there were no wrong answers.

{\small
\begin{longtable}[]{@{}llll@{}}
\toprule\noalign{}
test set & functions & threshold & not threshold \\
\midrule\noalign{}
\endhead
\bottomrule\noalign{}
\endlastfoot
all monotone, n = 5 & 7,\allowbreak{}581 & 3,\allowbreak{}287 & 4,\allowbreak{}294 \\
all regular in a fixed order, n = 6 & 1,\allowbreak{}173 & 1,\allowbreak{}113 & 60 \\
all regular in a fixed order, n = 7 & 44,\allowbreak{}315 & 29,\allowbreak{}375 & 14,\allowbreak{}940 \\
\end{longtable}}

The regular sets are the hard instances. They contain every threshold function up to relabelling, plus every non-threshold function that passes the order test.

\textbf{Cost.} In unoptimized Python, the pipeline that runs every heuristic before the exact step costs 23 ms per function at n = 7. A plain LP over all minimal and maximal points costs 4.8 ms. A lean ordering does better on typical inputs: order check, then Chow weights, then the tree, then the reduced LP. It costs 1.4 ms per function at n = 5, against 2.7 ms for LP alone, because the order check rejects all 4,294 non-threshold functions there with a two-point certificate. On the hard regular set at n = 7 the lean ordering costs 7.0 ms.

In the full tree pipeline at n = 7, at most about 13\% of threshold functions (roughly 3,960 of 29,375) need any node-level LP. In a compiled implementation the heuristic layers cost microseconds, so the tree's value depends on the implementation and on the input mix. Synthesis workloads are dominated by non-regular functions, which the order check removes almost for free.

\subsection{Worked examples, n = 7 to 10}

Four threshold functions, one per size, show each stage of the method taking over in turn: midpoints at n = 7, the exact step at n = 8, Chow proposals at n = 9, and the exact step again at n = 10. All four defeat the 2008 rules. Each was found by random search over integer weight vectors, keeping functions in which every variable is relevant and that have at most 60 prime implicants. Variables are a, b, c, \ldots{} in order of decreasing weight. Vectors such as (b3, c3, d3) give each variable's weight (w\_b = 3, \ldots), omitted variables have weight 0, and {[}w; T{]} lists weights and threshold.

{\small
\begin{longtable}[]{@{}
  >{\raggedright\arraybackslash}p{(\columnwidth - 10\tabcolsep) * \real{0.1667}}
  >{\raggedright\arraybackslash}p{(\columnwidth - 10\tabcolsep) * \real{0.1667}}
  >{\raggedright\arraybackslash}p{(\columnwidth - 10\tabcolsep) * \real{0.1667}}
  >{\raggedright\arraybackslash}p{(\columnwidth - 10\tabcolsep) * \real{0.1667}}
  >{\raggedright\arraybackslash}p{(\columnwidth - 10\tabcolsep) * \real{0.1667}}
  >{\raggedright\arraybackslash}p{(\columnwidth - 10\tabcolsep) * \real{0.1667}}@{}}
\toprule\noalign{}
\begin{minipage}[b]{\linewidth}\raggedright
n
\end{minipage} & \begin{minipage}[b]{\linewidth}\raggedright
realization {[}w; T{]}
\end{minipage} & \begin{minipage}[b]{\linewidth}\raggedright
prime implicants
\end{minipage} & \begin{minipage}[b]{\linewidth}\raggedright
merge nodes
\end{minipage} & \begin{minipage}[b]{\linewidth}\raggedright
where the 2008 rules fail
\end{minipage} & \begin{minipage}[b]{\linewidth}\raggedright
what settles it
\end{minipage} \\
\midrule\noalign{}
\endhead
\bottomrule\noalign{}
\endlastfoot
7 & {[}11, 9, 9, 9, 8, 5, 2; 31{]} & 18 & 2 & at the root (split on a) & midpoints (E3); Chow also works \\
8 & {[}11, 9, 8, 8, 7, 4, 3, 1; 25{]} & 22 & 5 & one level down (split on b) & only the exact step \\
9 & {[}13, 11, 11, 10, 7, 4, 4, 4, 1; 30{]} & 41 & 5 & two levels down (split on c) & Chow proposals (E4) \\
10 & {[}14, 14, 14, 13, 12, 8, 5, 4, 2, 1; 39{]} & 44 & 9 & five levels down & only the exact step \\
\end{longtable}}

\textbf{n = 7: two cofactors, two vectors.} At the root the cofactors pick (b3, c3, d3, e2, f2, g1) and (b1, c1, d1, e1, f1). They differ, so the 2008 rules reject F, and trying either vector on the other cofactor (E2) fails too. A point between the two vectors (E3) realizes both. The exact step returns the minimum-sum realization {[}5, 4, 4, 4, 3, 3, 1; 14{]} from a 26-row reduced system.

\textbf{n = 8: beyond every heuristic.} One level below the root, the cofactors pick (c3, d3, e3, f2, g1, h1) and (c2, d2, e2, f1, g1). Neither vector, no midpoint and no Chow proposal fits both, so all four extensions fail, as they do for about a third of canonical functions at n = 8. The exact step solves a 43-row system and returns {[}11, 9, 8, 8, 7, 4, 3, 1; 25{]}. Removing a single prime implicant, cdeg, makes the function non-threshold. The certificate is two true points and two false points with the same coordinate sum: bcd + aefg = cdeg + abf.

\textbf{n = 9: global information wins.} Two levels down, the cofactors pick (d2, e2, f1, g1, h1) and (d3, e2, f1, g1, h1), which differ only in one weight, and no local fix reconciles them. Each node's own Chow parameters (E4), which describe the node's function as a whole rather than its cofactors' vectors, realize every merge. Its near miss, without adfg, is certified by bcfg + ade = bce + adfg.

\textbf{n = 10: an inherited constraint.} Following a = 1, b = 0, c = 0, d = 1 and e = 0, the failing node is fg + fh + ghij. On its own it is easy: scaled resynthesis (E1) realizes it as {[}f5, g3, h3, i1, j1; 8{]}. Inside F, however, the don't-care orderings imposed by ancestor nodes (Lemma 2) forbid that rescaling, and no extension recovers. The exact step settles F with a 62-row system. This is the kind of failure that dominates as n grows: each local rule is sound, but the constraints they pass down interact.

\section{Enumeration by pair recursion}

Applying Theorem 1 to pairs of (n − 1)-variable canonical threshold functions, split on the weakest variable, enumerates every canonical threshold function of n variables exactly once. It reproduces every known count through n = 9.

\subsection{Recursion}

Fix the order x₀ ≽ x₁ ≽ \ldots{} ≽ xₙ. Each permutation class of positive threshold functions on n + 1 variables has exactly one member that is regular in this order. Split it on its weakest variable xₙ, so that A = F\textbar xₙ=1 and B = F\textbar xₙ=0. Then F is ordered-threshold if and only if all of the following hold:

\begin{enumerate}
\def\labelenumi{\arabic{enumi}.}
\tightlist
\item
  A and B are ordered-threshold on n variables.
\item
  B ≤ A.
\item
  (A with xᵢ = 0) ≤ (B with xᵢ = 1) for every i \textless{} n, which says that xᵢ ≽ xₙ.
\item
  cone(A) ∩ cone(B) admits \(T_{A}\) \textless{} \(T_{B}\), or \(T_{A}\) = \(T_{B}\) when A = B (xₙ irrelevant), by Theorem 1.
\end{enumerate}

Indices here run over the n + 1 variables x₀, \ldots, xₙ. Conditions 2 and 3 together say R(A) ≤ B ≤ A, where R(A)(p) = 1 exactly when A(p − eᵢ) = 1 for some i \textless{} n with pᵢ = 1. Conditions 1--3 make F regular in the full order, so the common vector of condition 4 can be chosen ordered, w₀ ≥ \ldots{} ≥ wₙ₋₁ ≥ \(T_{B}\) − \(T_{A}\) ≥ 0. Each F determines its pair, so level n + 1 is produced without duplicates. Each level stores every canonical function with one integer realization. Levels 1 to 7 are built in under a minute; levels 8 and 9 are stored as well (level 9 is released with the code), and level 10 is counted without being stored.

\subsection{Stages for each candidate pair}

\begin{enumerate}
\def\labelenumi{\arabic{enumi}.}
\tightlist
\item
  \textbf{Bit filters} for conditions 2 and 3, using machine-word operations vectorized over every B for a fixed A.
\item
  \textbf{Weight reuse.} Does A's stored realization also realize B? If not, does B's realize A? This is the 2008/2011 rule without the requirement that vectors already coincide.
\item
  \textbf{Midpoints.} Try λ\(W_{A}\) + μ\(W_{B}\) after rescaling, for (λ, μ) in \{1:1, 1:2, 2:1, 1:3, 3:1\}.
\item
  \textbf{Chow weights} of F.
\item
  \textbf{Certificate cache.} A non-threshold certificate is a set of points with fixed truth values. It rejects any later candidate where those points have the same values, so the 4,000 most recent certificates are checked with one bitwise matrix product.
\item
  \textbf{Exact LP} over minimal true and maximal false points. On rejection, a certificate is extracted, verified and cached.
\end{enumerate}

Every accepted F is re-verified on all input points before it is counted. The Chow stage runs after the midpoints and settles few pairs (fewer than 0.01\% at n = 9); Figures 4 and 5 count those together with weight reuse.

\begin{figure}[tbp]
\centering
\includegraphics[width=\linewidth]{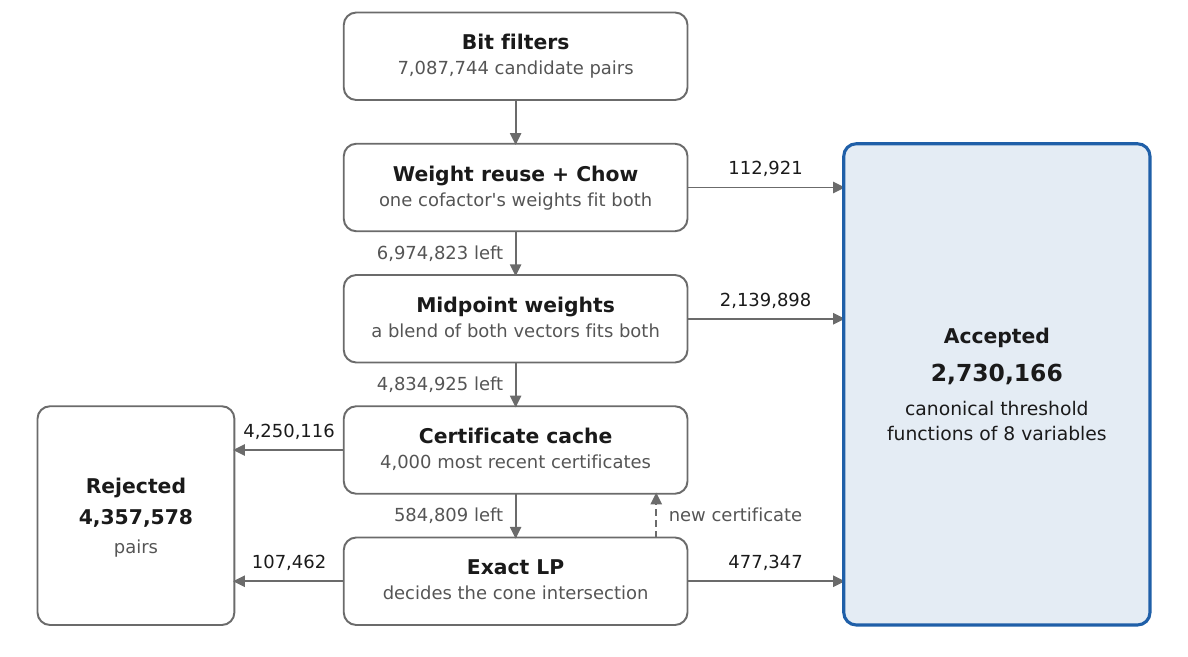}
\caption{The enumeration stages with the pair counts of the n = 8 run (this work)}
\label{fig:4}
\end{figure}

The accepted total, 2,730,166, is exactly the number of canonical threshold functions of 8 variables. Every LP rejection adds a certificate to the cache that sits upstream of it.

\subsection{Counting}

For a canonical F, the variables split into blocks of adjacent symmetric variables of sizes bₖ. Its orbit under relabelling has size n!/∏bₖ!, and these orbit sizes sum to the labelled positive count. Allowing each of the r relevant variables to be complemented gives 2ʳ threshold functions per labelled positive one, and summing gives A000609. Irrelevant variables have weight 0, so they form one trailing block of the canonical order: it enters n!/∏bₖ!, which chooses the relevant variables, but is never complemented. Each threshold function has exactly one complementation of its relevant variables that makes it positive, so every threshold function is counted once. Variable automorphisms of a threshold function only permute variables within a ≽-class, which is why block factorials give orbit sizes exactly.

\subsection{Results}

{\small
\begin{longtable}[]{@{}
  >{\raggedright\arraybackslash}p{(\columnwidth - 10\tabcolsep) * \real{0.1667}}
  >{\raggedright\arraybackslash}p{(\columnwidth - 10\tabcolsep) * \real{0.1667}}
  >{\raggedright\arraybackslash}p{(\columnwidth - 10\tabcolsep) * \real{0.1667}}
  >{\raggedright\arraybackslash}p{(\columnwidth - 10\tabcolsep) * \real{0.1667}}
  >{\raggedright\arraybackslash}p{(\columnwidth - 10\tabcolsep) * \real{0.1667}}
  >{\raggedright\arraybackslash}p{(\columnwidth - 10\tabcolsep) * \real{0.1667}}@{}}
\toprule\noalign{}
\begin{minipage}[b]{\linewidth}\raggedright
n
\end{minipage} & \begin{minipage}[b]{\linewidth}\raggedright
candidate pairs
\end{minipage} & \begin{minipage}[b]{\linewidth}\raggedright
canonical
\end{minipage} & \begin{minipage}[b]{\linewidth}\raggedright
labelled positive (A002078)
\end{minipage} & \begin{minipage}[b]{\linewidth}\raggedright
all threshold (A000609)
\end{minipage} & \begin{minipage}[b]{\linewidth}\raggedright
implementation and time
\end{minipage} \\
\midrule\noalign{}
\endhead
\bottomrule\noalign{}
\endlastfoot
5 & 119 & 119 & 3,\allowbreak{}287 & 94,\allowbreak{}572 & Python, \textless{} 0.1 s \\
6 & 1,\allowbreak{}173 & 1,\allowbreak{}113 & 244,\allowbreak{}158 & 15,\allowbreak{}028,134 & Python, 1 s \\
7 & 39,\allowbreak{}033 & 29,\allowbreak{}375 & 66,\allowbreak{}291,591 & 8,\allowbreak{}378,070,\allowbreak{}864 & Python, 8 s \\
8 & 7,\allowbreak{}087,744 & 2,\allowbreak{}730,166 & 68,\allowbreak{}863,243,\allowbreak{}522 & 17,\allowbreak{}561,539,\allowbreak{}552,946 & Python, 50 min on 2 cores; C++, 53 s on 2 cores \\
9 & 11,\allowbreak{}017,931,\allowbreak{}200 & \textbf{993,\allowbreak{}061,484} & \textbf{281,\allowbreak{}814,234,\allowbreak{}754,247} & \textbf{144,\allowbreak{}130,531,\allowbreak{}453,121,\allowbreak{}108} & C++/CUDA, 30 min on one A100 + 48 cores \\
\end{longtable}}

Every A000609 entry matches the published values \cite{r2,r3,r4,r5,r6}. The canonical counts are A000617; the n = 9 value was first found by Tautenhahn \cite{r38}. The n = 9 labelled count also agrees with the binomial transform of A002079, and the self-dual subtotal of the n = 9 run equals A000609(8) = 17,561,539,552,946. The n = 9 run had no unresolved pairs and no failed verifications; 580,711,988 pairs (5.3\%) reached the LP stage.

\begin{figure}[tbp]
\centering
\includegraphics[width=\linewidth]{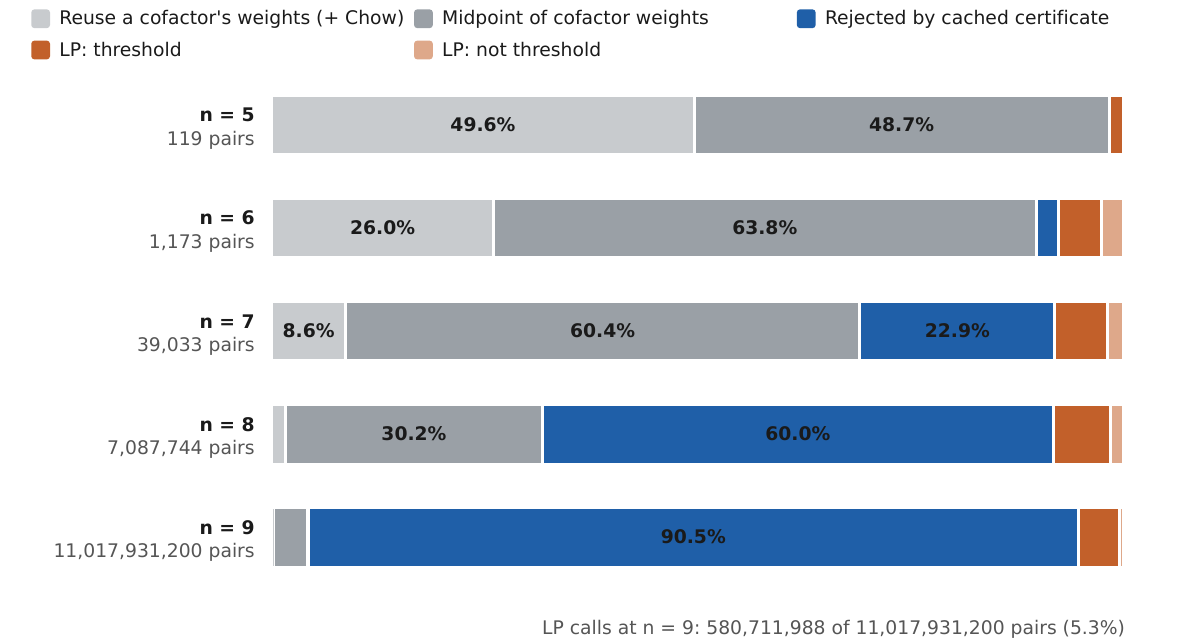}
\caption{Share of candidate pairs settled at each stage, n = 5–9 (n ≤ 8 Python, n = 9 C++/CUDA; this work)}
\label{fig:5}
\end{figure}

As n grows, the work shifts from accepting to rejecting, and certificate reuse is what keeps rejection cheap: at n = 8, 107,462 certificates reject 4.25 million pairs. Weight reuse, the original merge rule (counted with the few Chow acceptances), settles only 1.6\% of pairs at n = 8.

\section{By-product: an independent check of A109455}

The stored levels give exact counts of threshold functions up to permutation of variables. They reproduce, independently, every term of A109455 through n = 8: the corrected n = 6 term 38,456 (Knuth's table \cite{r25} gives 590,440) and the terms 2,490,634 and 550,112,272 for n = 7 and 8, which J. Guillochon added to the OEIS entry in September 2026 \cite{r6}.

\textbf{Formula.} A109455 counts threshold functions of n variables up to permutation of the variables \cite{r6,r25}. A threshold function is a canonical positive function with some relevant inputs complemented. Its permutation automorphisms are exactly the products of symmetric groups on its ≽-classes. The orbits of that group on complementation patterns are therefore counted by how many variables are complemented in each relevant block. Hence:

\begin{equation*}
\mathrm{A109455}(n) = \sum_{\text{canonical } F} \;\prod_{\text{relevant blocks } k} (b_k + 1)
\end{equation*}

\textbf{Values.} The formula gives 4, 10, 34, 178 and 1,720 for n = 1 to 5, matching OEIS. It gives 38,456 for n = 6, 2,490,634 for n = 7 and, from the stored level 8, 550,112,272 for n = 8, all equal to the current OEIS values \cite{r6}. The listed n = 9 term, 448,764,716,674, can be checked the same way from the released level-9 records.

\textbf{Independent check at n = 6.} We generated all 15,028,134 threshold functions of six variables, matching A000609(6). We counted fixed points for one permutation of each cycle type and applied Burnside's lemma. The result is 38,456 orbits with zero remainder, agreeing with the formula. This confirms that the value 590,440 given in \cite{r25} is an error, as the OEIS entry now also records.

\textbf{Not new.} A002079(9) = 281,196,831,947,304 follows from A000609(9) by subtracting the lower terms, with zero remainder. It also appears in the n = 9 chamber table of \cite{r27}.

\section{n = 9 and n = 10}

n = 9 is complete (Section 7.4): 993,061,484 canonical functions, with A000609(9) and the self-dual checksum reproduced, first in 30 minutes on one A100 with 48 CPU cores and again, with the n = 10 pipeline described below, in 33 minutes on one A100 with 32 cores. The pre-run estimates in 9.1 are kept for comparison. n = 10, which gives the first new term of A000609 since 2006, was computed in full on CPU nodes with certificate-guided pruning on 30 November and 1 December 2026: A000609(10) = 4,728,660,917,276,019,846,718, from 1,435,237,331,612 canonical functions, with every check completed so far passed (9.2, 9.3).

\subsection{n = 9}

The input is level 8: 2,730,166 canonical functions, each with a stored integer realization. That is about 90 MB of truth tables, plus 256 precomputed weight sums per function for the midpoint stage, about 2.8 GB.

{\small
\begin{longtable}[]{@{}
  >{\raggedright\arraybackslash}p{(\columnwidth - 4\tabcolsep) * \real{0.3333}}
  >{\raggedright\arraybackslash}p{(\columnwidth - 4\tabcolsep) * \real{0.3333}}
  >{\raggedright\arraybackslash}p{(\columnwidth - 4\tabcolsep) * \real{0.3333}}@{}}
\toprule\noalign{}
\begin{minipage}[b]{\linewidth}\raggedright
stage
\end{minipage} & \begin{minipage}[b]{\linewidth}\raggedright
n = 9 workload
\end{minipage} & \begin{minipage}[b]{\linewidth}\raggedright
estimate on one A100
\end{minipage} \\
\midrule\noalign{}
\endhead
\bottomrule\noalign{}
\endlastfoot
bit filter & 2.73M² ≈ 7 × 10¹² pair tests & minutes \\
weight reuse and midpoints & $\sim$10¹⁰ pairs × $\sim$6,\allowbreak{}000 integer operations & minutes \\
certificate cache & $\sim$7 × 10⁹ pairs against a larger cache & minutes \\
exact LP residual & $\sim$5 × 10⁸ to 10⁹ LPs with 10 variables & 1--10 h on a 32--64-core host \\
\end{longtable}}

Candidate pairs per A grew 10 → 35 → 241 from n = 6 to 8. That suggests about 10¹⁰ pairs at n = 9, with a plausible range of 3 × 10⁹ to 3 × 10¹⁰. Running the bit filter alone first measured this exactly (11,017,931,200 pairs) and fixed the schedule. LPs needed no exact arithmetic, because every result was verified in integers. The run was self-checking: it had to reproduce, and did reproduce, A000609(9) = 144,130,531,453,121,108 \cite{r5}.

\subsection{n = 10}

{\small
\begin{longtable}[]{@{}
  >{\raggedright\arraybackslash}p{(\columnwidth - 6\tabcolsep) * \real{0.2500}}
  >{\raggedright\arraybackslash}p{(\columnwidth - 6\tabcolsep) * \real{0.2500}}
  >{\raggedright\arraybackslash}p{(\columnwidth - 6\tabcolsep) * \real{0.2500}}
  >{\raggedright\arraybackslash}p{(\columnwidth - 6\tabcolsep) * \real{0.2500}}@{}}
\toprule\noalign{}
\begin{minipage}[b]{\linewidth}\raggedright
quantity
\end{minipage} & \begin{minipage}[b]{\linewidth}\raggedright
n = 9 (complete)
\end{minipage} & \begin{minipage}[b]{\linewidth}\raggedright
n = 10, estimated (500 random blocks of 256 parents; 95\% intervals)
\end{minipage} & \begin{minipage}[b]{\linewidth}\raggedright
n = 10, exact (full run)
\end{minipage} \\
\midrule\noalign{}
\endhead
\bottomrule\noalign{}
\endlastfoot
canonical functions at the previous level & 2,\allowbreak{}730,166 & 993,\allowbreak{}061,484 & 993,\allowbreak{}061,484 \\
candidate pairs & 11,\allowbreak{}017,931,\allowbreak{}200 & 1.9 × 10¹⁴ (±56\%; 20 blocks) & not listed (pruned search) \\
pairs reaching the leaves of the pruned search & --- & 1.08 × 10¹³ (±8\%) & 11,\allowbreak{}042,354,\allowbreak{}296,616 \\
pairs reaching an exact LP & 580,\allowbreak{}711,988 (5.3\%) & 1.04 × 10¹² (±6\%; about 0.55\%) & 1,\allowbreak{}037,731,\allowbreak{}068,850 \\
canonical threshold functions & 993,\allowbreak{}061,484 & 1.43 × 10¹² (±5.3\%) & 1,\allowbreak{}435,237,\allowbreak{}331,612 \\
all threshold functions, A000609 & 144,\allowbreak{}130,531,\allowbreak{}453,121,\allowbreak{}108 & 4.72 × 10²¹ (±5.4\%) & 4,\allowbreak{}728,660,\allowbreak{}917,276,\allowbreak{}019,846,\allowbreak{}718 \\
self-dual total (must equal A000609(n − 1)) & 17,\allowbreak{}561,539,\allowbreak{}552,946 = A000609(8) & 1.51 × 10¹⁷ (±22\%) & 144,\allowbreak{}130,531,\allowbreak{}453,121,\allowbreak{}108 = A000609(9) \\
\end{longtable}}

The estimator was first checked on n = 9, where every estimate from 60 random blocks contained the exact value. At n = 10 the 500-block self-dual estimate, 1.51 × 10¹⁷ ± 22\%, contains the value it must equal, A000609(9) = 1.44 × 10¹⁷. The exact totals of the full run differ from the estimates by +0.09\% (canonical) and +0.08\% (all), inside the stated intervals. The same 20 blocks gave identical counts on three code paths: the CPU path, the GPU certificate waves and the pruned search below.

Four advances made n = 10 feasible; the first two were planned before the n = 9 run, and measuring that run found the other two:

\begin{enumerate}
\def\labelenumi{\arabic{enumi}.}
\tightlist
\item
  \textbf{Indexed pair generation.} The level's tables are sorted under a bit permutation; for each A, a depth-first walk of this implicit trie returns exactly the B with R(A) ≤ B ≤ A. (R(A) is defined in Section 7.1.) Truth-table positions are ordered by decreasing product of the bit's entropy over the level and how often a parent fixes it, both estimated from up to two million parents, so the most constrained and most informative bits are decided first. It reproduces the n = 9 total of 11,017,931,200 pairs with work proportional to the pairs found, about 190× faster than the all-pairs scan that would need 10¹⁸ tests at n = 10.
\item
  \textbf{A cheaper exact LP.} Every F produced is regular, so an ordered realization exists whenever any does. The LP uses only shift-extreme boundary points (19 on average at n = 9 instead of 91) and ordered weights, and integer rounding is screened on the boundary before full verification. A yes-LP costs 16 µs instead of 58 µs; rejections still come from the full LP, because a certificate from the reduced LP may rely on the ordering constraints; only a certificate over truth-table points alone can be cached and applied to other candidates as a bit condition, which is what makes certificate pruning sound.
\item
  \textbf{Certificates first.} At n = 10 almost every pair is rejected by a per-A certificate learned earlier in the same group. Testing those certificates before the weight-based acceptance stages leaves every decision unchanged and made n = 9 blocks about 5× faster.
\item
  \textbf{Certificate waves on the GPU.} Each GPU holds only the 64 GB of level-9 truth tables. It tests every live pair against the certificates it has not yet seen; the host takes a few survivors per A through the exact path, learning new certificates, and the next wave filters again. The GPU performs 98.5\% of the rejections at n = 10.
\end{enumerate}

The run is split into 64 shards that interleave batches of 1,024 parents across the whole range, with a checkpoint after every batch, so it proceeds in bookings of one to four hours on whatever nodes are free; when a booking ends, the next job claims its shards and resumes them. The level and its pair index (226 GB) are loaded from a memory-mapped snapshot that every process on a node shares. Totals are kept in 128-bit integers, since A000609(10) exceeds 2⁶⁴.

\textbf{Certificate-guided pruning.} Once A is fixed, every certificate becomes a condition on B alone: some bits must be 1, others 0. The index search fixes B's bits one at a time, so it discards a whole branch as soon as the bits fixed on its path satisfy a known certificate. Certificates learned from survivors apply at once to the rest of that parent's search, through a lock-free store shared by the threads working on that parent. Every skipped pair is covered by a valid certificate, so counts are unchanged: the implementation reproduces all of n = 8 under repeated multi-threaded stress runs and gives counts identical to the unpruned paths on n = 9 and n = 10 blocks. At n = 10 it changes the economics. Of about 1.9 × 10¹⁴ candidate pairs, only 1.1 × 10¹³ reach the leaves of the search, and a process with 32 threads settles a block of 256 parents in about 1--2 s. The projected cost of the full count fell from about 4,750 A100-hours with GPU certificate waves to about 150 node-hours on 128-core CPU nodes, with no GPU at all; the full run used 137 node-hours. Within one process, scaling is limited by contention: on a node with two 64-core AMD EPYC 9534 processors, one process with 128 threads took 1.8× longer per block than one with 32, while four processes of 32 threads sharing one snapshot ran without slowing each other, giving 7× the node throughput of the single process; eight processes of 16 threads did slightly better. If the cost follows the number of threshold functions rather than the number of candidates, the method is close to output-sensitive, which is what any attempt at n ≥ 11 would need, together with counting branches without listing them. Reverse-search enumeration of arrangement regions \cite{r32} remains an alternative worth comparing.

\subsection{Verification of a new term}

An unprecedented count needs independent evidence. Three kinds were planned, and all three are now in place:

\begin{itemize}
\tightlist
\item
  \textbf{Self-dual checksum.} A000609(n) equals the number of self-dual threshold functions of n + 1 variables \cite{r6,r28}. The self-dual subset of the n = 10 run must therefore sum to the known A000609(9), and the n = 9 run can test this against A000609(8).
\item
  \textbf{A second recursion} that splits on the strongest variable, giving an independent count (Section 9.4).
\item
  \textbf{Deterministic per-batch totals}, published with the code and run logs; at n = 10 the functions and certificates themselves are verified in memory but not stored.
\end{itemize}

The full run started on 30 November 2026 on 128-core CPU nodes of the Sol cluster at Arizona State University \cite{r35} and finished on 1 December 2026, after 1,094 process-hours of 16 threads, about 137 node-hours, in bookings of one to four hours on whatever nodes were free. For the last fifth of the batches, each unfinished shard was split four ways, and the new processes skipped every batch their shard had already recorded. Every check passed. No pair was left unresolved and no verification failed. The self-dual total equals A000609(9) = 144,130,531,453,121,108 exactly. The 8,583 batches that were computed twice, once by a shard and once by its split, gave identical results. The canonical and total counts lie inside the sampling intervals of 9.2. The self-dual identity covers only the self-dual slice, about 0.003\% of the total, and congruence tests on the totals cannot see errors that drop or double whole classes. The rest of the count is confirmed by the independent recount of Section 9.4, which reproduces it exactly. A rerun of a fixed 1\% sample of batches on the unpruned path was also planned; it is still queued, and its result will be posted with the code. The run also gives new terms of related OEIS sequences \cite{r6}: A000617(10) and A000619(10) directly and, by standard transforms, A002078, A002079 and A000615 at n = 9 and 10, A002077 and A002080 at n = 10 and 11, A001529(10), and A116986 at n = 9 and 10. After review by the OEIS editors, A000609(10) and the new terms of A000617, A000619, A000615, A001529, A002077, A002078, A002079, A002080 and A116986 were added to the encyclopedia between 2 and 6 December 2026.

\subsection{An independent recount}

The recount builds each canonical function from its cofactors on the strongest variable z instead of the weakest: F(z, y) = z·A(y) + B(y), with A and B ordered threshold functions of n − 1 variables, B\textbar y₀=1 ≤ A\textbar y₀=0, and F threshold exactly when A and B share a weight vector (the same theorem, applied to a different variable). Every canonical F arises from exactly one such pair. The two recursions therefore test different candidate pairs: at n = 9, 11.0 × 10⁹ for the weakest split against 45.4 × 10⁹ for the strongest. An error in one search that drops or doubles functions is not repeated in the other.

The recount shares no code with the enumerator. It has its own pair index (halves on y₀ and down-sets of level n − 2), its own accept stages, and a small dense simplex whose every answer is checked exactly, with the exact rational simplex of GLPK \cite{r39} as the fallback. Every acceptance is verified against integer weights on the critical points of F, and every rejection carries a Farkas certificate checked in integer arithmetic. Pruning works differently too: a certificate found for a partly known function, with A known only on y₀ = 0 or B only on y₀ = 1, rejects a whole group of parents against a whole bucket of candidates in one step. Orbit sizes come from Chow parameters, using the fact that two variables of a threshold function are symmetric exactly when their Chow parameters are equal, rather than from swapping variables. Before counting, the recount re-checked the stored levels 0 to 9 from scratch: every function against its stored weights, with no repeats, and the totals against A000617 and A000609. At level 9 that is 993,061,484 functions, the count first found by Tautenhahn \cite{r38}.

The recount reproduces n = 2 to 9 exactly. On 7 and 8 December 2026 it reproduced n = 10 on the Sol cluster \cite{r35}: 1,435,237,331,612 canonical functions, A000609(10) = 4,728,660,917,276,019,846,718, and the self-dual total A000609(9), with no unresolved pair and no failed verification among 3.10 × 10¹⁵ candidate pairs. 99.0\% of the pairs were rejected in whole groups. The run took about 15,000 core-hours, comparable to the 137 node-hours of the main run. It also counts two related sequences directly: the 4,619,241,224,480,839,446 labelled positive threshold functions, A002078(10), which agrees with the value derived from A000609(10), and the 52,980,624 NP-classes of self-dual threshold functions, A001532(10). This confirms W. Lan's 2010 value of A001532(10), which had been published without a method. The code is in the repository's recount directory, and its per-item results and logs are in release n10-recount.

\section{Conclusion and reproducibility}

Read as a cone intersection, the cofactor decomposition built for threshold-logic synthesis is an exact recognizer and an enumerator that reproduces every known count through n = 9 and gives the first new term of A000609 since 2006.

The original rules capture the chain-shaped class. Four LP-free extensions cover about 95\% of canonical threshold functions at n = 7. An exact step at the failing node completes recognition, with a proof attached to every answer. For counting, two ingredients carry the load: realizations stored with each function, and the reuse of non-threshold certificates across candidate pairs. An independent check of A109455 through n = 8 follows directly.

\textbf{Limitations.} The 2008 rules are described informally in \cite{r14}; our reconstruction may differ from the authors' implementation in edge cases, although the chain-shaped characterization does not depend on those details. Recognition results cover positive functions; general functions reduce to these by complementing inputs \cite{r1}. Coverage of the extensions is measured on canonical functions and is lower on labelled ones. The n = 10 count is confirmed by the self-dual identity, by agreement with the sampling estimates, and by an independent recount by a second recursion; both computations take the stored nine-variable functions as input, which the recount re-checks from scratch.

\textbf{Open questions.}

\begin{itemize}
\tightlist
\item
  The chain-shaped class strictly contains the unate cascades. Does it have a closed description or an exact count for each n?
\item
  Can cofactor cones be represented compactly enough to intersect them without an LP?
\item
  What is the exact growth rate of candidate pairs per function?
\end{itemize}

\textbf{Code and data.} Everything is in the public repository github.com/tejaswigowda/tlf-enum (MIT for code, CC BY 4.0 for data):

\begin{itemize}
\tightlist
\item
  \texttt{tlenum.cu}, \texttt{tl\_core.cuh}: the enumerator (CUDA and CPU builds from one source): indexed pair generation, certificate waves, exact LP, snapshots, shards.
\item
  \texttt{heur.cpp}: the heuristic rows of the table in Section 4.1, checked function by function against the Python reference \texttt{mmlft3.py}.
\item
  \texttt{exact2.py}, \texttt{tlenum.py}, \texttt{build\_level.py}: the Python reference pipeline (n ≤ 8).
\item
  \texttt{finalize.py}, \texttt{merge\_shards.py}, \texttt{records\_to\_level.py}, \texttt{resolve\_overflow.py}: totals, checks and data conversion. The directory campaign/n10 holds the job scripts of the n = 10 run and its final merge and checks, n10final.py; release n10-counts holds every per-batch count and the run logs.
\item
  \texttt{recount/recount.cpp}: the independent recount by the strongest-variable split (Section 9.4), with its job scripts and merge; release n10-recount holds its per-item results and logs (SHA-256 of the source \texttt{7c9d635a7f72110f\allowbreak 00b92b72080aaf3b\allowbreak 41613663f789b9cc\allowbreak 24bcab0f25a3f0dd}).
\item
  Release \texttt{n9-records}: all 993,061,484 level-9 functions with verified integer realizations (17.6 GB compressed; SHA-256 of the raw data \texttt{05ea099fc4f2c03e\allowbreak 80beae06a6e23285\allowbreak d0aba716786e404a\allowbreak e558fa12049a2a39}).
\end{itemize}

Running \texttt{python3\ tlenum.py\ 7} rebuilds levels 1 to 7 in under a minute; the CUDA build reproduces n = 9 in about half an hour on one A100.

\section*{Acknowledgments}
\addcontentsline{toc}{section}{Acknowledgments}

The n = 9 and n = 10 computations were carried out on the Sol supercomputer at Arizona State University, operated by ASU Research Computing \cite{r35,r36}: the n = 9 runs on its NVIDIA A100 GPU nodes (the partition described in \cite{r36}) and the n = 10 count on its 128-core AMD EPYC 9534 CPU nodes.

\textbf{Use of AI tools.} Code development, performance engineering (the GPU kernels, the snapshot and sharding infrastructure, and the certificate-pruning implementation), parts of the data analysis, and drafting of parts of the text were carried out with the assistance of Claude (Anthropic), a large language model. The author designed the study, directed the work, ran all computations, and checked every result. The counts through n = 9 do not depend on trusting that code: every accepted function carries an integer realization that is verified exactly, every rejection carries an LP or Farkas certificate, the self-dual total at each level is checked against the independently known A000609(n − 1), and the n = 10 samples were reproduced exactly by independent CPU, GPU and pruning code paths. At n = 10 the functions and certificates are verified in memory but not stored; the total was confirmed by an independent recount written separately and sharing no code with the enumerator (Section 9.4). The author takes full responsibility for the content of this paper.


\begin{thebibliography}{99}
\bibitem{r1} S. Muroga. \emph{Threshold Logic and Its Applications.} Wiley-Interscience, 1971.

\bibitem{r2} S. Muroga, I. Toda, M. Kondo. Majority decision functions of up to six variables. \emph{Mathematics of Computation} 16(80) (1962), 459--472.

\bibitem{r3} R. O. Winder. Enumeration of seven-argument threshold functions. \emph{IEEE Trans. Electronic Computers} EC-14(3) (1965), 315--325, doi:10.1109/PGEC.1965.264114; correction, EC-16(2) (1967), 231.

\bibitem{r4} S. Muroga, T. Tsuboi, C. R. Baugh. Enumeration of threshold functions of eight variables. \emph{IEEE Trans. Computers} C-19(9) (1970), 818--825, doi:10.1109/T-C.1970.223046. \url{https://people.eecs.berkeley.edu/~alanmi/publications/other/01671639_002.pdf}

\bibitem{r5} N. Gruzling. Linear separability of the vertices of an n-dimensional hypercube. M.Sc. thesis, University of Northern British Columbia, 2006.

\bibitem{r6} OEIS Foundation. Sequences \href{https://oeis.org/A000609}{A000609}, A000617, \href{https://oeis.org/A002079}{A002079}, A000615, A000619, A001529, A002077, A002078, A002080, A116986 and \href{https://oeis.org/A109455}{A109455}. \emph{The On-Line Encyclopedia of Integer Sequences}, accessed 6 Dec 2026.

\bibitem{r7} C. K. Chow. On the characterization of threshold functions. \emph{Proc. 2nd Annual Symposium on Switching Circuit Theory and Logical Design}, 1961, 34--38.

\bibitem{r8} C. C. Elgot. Truth functions realizable by single threshold organs. \emph{Proc. 2nd Annual Symposium on Switching Circuit Theory and Logical Design}, 1961, 225--245, doi:10.1109/FOCS.1961.39.

\bibitem{r9} R. O. Winder. Chow parameters in threshold logic. \emph{Journal of the ACM} 18(2) (1971), 265--289, doi:10.1145/321637.321647.

\bibitem{r10} M. L. Dertouzos. \emph{Threshold Logic: A Synthesis Approach.} MIT Press, 1965.

\bibitem{r11} U. N. Peled, B. Simeone. Polynomial-time algorithms for regular set-covering and threshold synthesis. \emph{Discrete Applied Mathematics} 12(1) (1985), 57--69.

\bibitem{r12} Yu. A. Zuev. Asymptotics of the logarithm of the number of Boolean threshold functions. \emph{Soviet Mathematics Doklady} 39(3) (1989), 512--513; Russian original in \emph{Doklady Akademii Nauk SSSR} 306(3) (1989), 528--530.

\bibitem{r13} A. A. Irmatov. Asymptotics of the number of threshold functions and the singularity probability of random \{±1\}-matrices. \emph{Doklady Mathematics} 101(3) (2020), 247--249, doi:10.1134/S1064562420030096.

\bibitem{r14} T. Gowda, S. Vrudhula. Decomposition based approach for synthesis of multi-level threshold logic circuits. \emph{Proc. 13th Asia and South Pacific Design Automation Conference (ASP-DAC)}, Seoul, 2008, 125--130.

\bibitem{r15} T. Gowda, S. Vrudhula, N. Kulkarni, K. Berezowski. Identification of threshold functions and synthesis of threshold networks. \emph{IEEE Trans. Computer-Aided Design} 30(5) (2011), 665--677, doi:10.1109/TCAD.2010.2100232.

\bibitem{r16} T. L. Gowda. \emph{Threshold Logic Properties and Methods: Applications to Post-CMOS Design Automation and Gene Regulation Modeling.} Ph.D.~dissertation, Arizona State University, 2011. \url{https://keep.lib.asu.edu/system/files/c7/61045/tmp/package-nMEwDp/LingeGowda_asu_0010E_11916.pdf}

\bibitem{r17} R. Zhang, P. Gupta, L. Zhong, N. K. Jha. Threshold network synthesis and optimization and its application to nanotechnologies. \emph{IEEE Trans. Computer-Aided Design} 24(1) (2005), 107--118.

\bibitem{r18} A. Neutzling, M. G. A. Martins, V. Callegaro, A. I. Reis, R. P. Ribas. A simple and effective heuristic method for threshold logic identification. \emph{IEEE Trans. Computer-Aided Design} 37(5) (2018), 1023--1036, doi:10.1109/TCAD.2017.2729403. \url{https://cseweb.ucsd.edu/classes/fa23/cse248-a/papers/logic/Threshold_Logic.pdf}

\bibitem{r19} C.-H. Liu, C.-C. Lin, Y.-C. Chen, C.-C. Wu, C.-Y. Wang, S. Yamashita. Threshold function identification by redundancy removal and comprehensive weight assignments. \emph{IEEE Trans. Computer-Aided Design} 38(12) (2019), 2284--2297, doi:10.1109/TCAD.2018.2878181.

\bibitem{r20} C.-C. Lin, C.-H. Liu, Y.-C. Chen, C.-Y. Wang. A new necessary condition for threshold function identification. \emph{IEEE Trans. Computer-Aided Design} 39(12) (2020), 5304--5308, doi:10.1109/TCAD.2020.2964768.

\bibitem{r21} M.-J. Li, Y.-C. Yen, Y.-T. Li, Y.-C. Chen, C.-Y. Wang. A constructive approach for threshold function identification. \emph{ACM Trans. Design Automation of Electronic Systems} 28(5) (2023), 86:1--86:19, doi:10.1145/3606371.

\bibitem{r22} C. Yen, M.-J. Li, Y.-T. Li, Y.-C. Chen, I. Chen, C.-Y. Wang. 9-input threshold function identification using a new necessary condition of threshold function. \emph{IEEE Trans. Computer-Aided Design} 43(12) (2024), 4676--4686, doi:10.1109/TCAD.2024.3399664.

\bibitem{r23} V. Beiu, J. M. Quintana, M. J. Avedillo. VLSI implementations of threshold logic: a comprehensive survey. \emph{IEEE Trans. Neural Networks} 14(5) (2003), 1217--1243, doi:10.1109/TNN.2003.816365.

\bibitem{r24} Q. Huangfu, J. A. J. Hall. Parallelizing the dual revised simplex method. \emph{Mathematical Programming Computation} 10(1) (2018), 119--142, doi:10.1007/s12532-017-0130-5.

\bibitem{r25} D. E. Knuth. \emph{The Art of Computer Programming, Volume 4A: Combinatorial Algorithms, Part 1}, Section 7.1.1. Addison-Wesley, 2011.

\bibitem{r26} M. A. Alekseyev. On the number of two-dimensional threshold functions. \emph{SIAM J. Discrete Mathematics} 24(4) (2010), 1617--1631; \href{https://arxiv.org/abs/math/0602511}{arXiv:math/0602511}.

\bibitem{r27} K. Ascher, C. Dubé, D. Gershenson, E. Hou. Enumerating Hassett's wall and chamber decomposition of the moduli space of weighted stable curves. \href{https://arxiv.org/abs/1709.03663}{arXiv:1709.03663}, 2017.

\bibitem{r28} A. D. King. Comments on A002080 and related sequences based on threshold functions. OEIS, 17 March 2023.

\bibitem{r29} S.-T. Hu. \emph{Threshold Logic.} University of California Press, 1965.

\bibitem{r30} P. Kaszerman. A geometric test-synthesis procedure for a threshold device. \emph{Information and Control} 6(4) (1963), 381--398, doi:10.1016/S0019-9958(63)80014-5.

\bibitem{r31} A. Schrijver. \emph{Theory of Linear and Integer Programming.} Wiley, 1986.

\bibitem{r32} D. Avis, K. Fukuda. Reverse search for enumeration. \emph{Discrete Applied Mathematics} 65(1--3) (1996), 21--46, doi:10.1016/0166-218X(95)00026-N.

\bibitem{r33} I. Hubara, M. Courbariaux, D. Soudry, R. El-Yaniv, Y. Bengio. Binarized neural networks. \emph{Advances in Neural Information Processing Systems} 29 (2016).

\bibitem{r34} T. Gowda, S. Vrudhula, G. Konjevod. A non-ILP based threshold logic synthesis methodology. Proc. International Workshop on Logic and Synthesis (IWLS), 2007, 222--229. https://keep.lib.asu.edu/items/150901

\bibitem{r35} D. M. Jennewein, J. Lee, C. Kurtz, W. Dizon, I. Shaeffer, A. Chapman, A. Chiquete, J. Burks, A. Carlson, N. Mason, A. Kobawala, T. Jagadeesan, P. B. Basani, T. Battelle, R. Belshe, D. McCaffrey, M. Brazil, C. Inumella, K. Kuznia, J. Buzinski, D. D. Shah, S. M. Dudley, G. Speyer, J. Yalim. The Sol supercomputer at Arizona State University. In Practice and Experience in Advanced Research Computing (PEARC '23), Portland, OR, July 2023, pp.~296--301. ACM, New York. https://doi.org/10.1145/3569951.3597573

\bibitem{r36} TOP500. Sol -- PowerEdge XE8545, AMD EPYC 7413 24C 2.65 GHz, NVIDIA A100 SXM4 80 GB, Arizona State University (the GPU partition; the EPYC 9534 CPU nodes used for n = 10 are not part of this entry). https://top500.org/system/180227/, accessed 30 Nov 2026.

\bibitem{r37} X. Xie. Boolean threshold functions, neuron capacity, and memory retrieval. \href{https://arxiv.org/abs/2609.29756}{arXiv:2609.29756}, 2026.

\bibitem{r38} N. Tautenhahn. \emph{Enumeration einfacher Spiele mit Anwendungen in der Stimmgewichtsverteilung.} Master's thesis, University of Bayreuth, 2008.

\bibitem{r39} A. Makhorin. \emph{GNU Linear Programming Kit}, version 5.0. Free Software Foundation, https://www.gnu.org/software/glpk/, 2020.
\end{thebibliography}
\end{document}